\documentclass[%
  reprint,
  aps,
  prb,
  amsmath,amssymb,
  superscriptaddress,
  floatfix,
  nofootinbib
]{revtex4-2}

\usepackage{graphicx}
\usepackage{dcolumn}
\usepackage{bm}
\usepackage{siunitx}
\usepackage[colorlinks=true,linkcolor=blue,citecolor=blue,urlcolor=blue]{hyperref}
\usepackage{amsmath}
\usepackage{xcolor}

\begin{document}

\title{Cross-Validated Charge Noise Analysis in FD-SOI Quantum Dots at Millikelvin Temperatures}
% --------------------------- Authors
\author{Sounak Samanta\texorpdfstring{\textsuperscript{$\dagger$}}{}}
\email{sounak@iitb.ac.in}
\affiliation{Department of Physics, Indian Institute of Technology Bombay, Mumbai 400076, India}

\author{Abhinav Bijlani\texorpdfstring{\textsuperscript{$\dagger$}}{}}
\affiliation{Department of Physics, Indian Institute of Technology Bombay, Mumbai 400076, India}

\author{Arnav Jain}
\affiliation{Department of Physics, Indian Institute of Technology Bombay, Mumbai 400076, India}

\author{Kanishk Modi}
\affiliation{Department of Physics, Indian Institute of Technology Bombay, Mumbai 400076, India}

\author{Sandipan Biswas}
\affiliation{Department of Physics, Indian Institute of Technology Bombay, Mumbai 400076, India}

\author{Varsha Jangir}
\affiliation{Department of Physics, Indian Institute of Technology Bombay, Mumbai 400076, India}

\author{Siddarth Rastogi}
\affiliation{Department of Physics, Indian Institute of Technology Bombay, Mumbai 400076, India}

\author{Lokesh Patra}
\affiliation{Department of Physics, Indian Institute of Technology Bombay, Mumbai 400076, India}

\author{Samaresh Das}
\affiliation{Centre for Applied Research in Electronics (CARE), Indian Institute of Technology Delhi, New Delhi 110016, India}

\author{Uditendu Mukhopadhyay}
\affiliation{Department of Physics, Indian Institute of Technology Bombay, Mumbai 400076, India}
\affiliation{Centre of Excellence in Quantum Information, Computing, Science $\&$ Technology, Indian Institute of Technology Bombay, Mumbai 400076, India}

\author{Suddhasatta Mahapatra}
\affiliation{Department of Physics, Indian Institute of Technology Bombay, Mumbai 400076, India}
\affiliation{Centre of Excellence in Quantum Information, Computing, Science $\&$ Technology, Indian Institute of Technology Bombay, Mumbai 400076, India}

\begin{abstract}

Fully depleted silicon-on-insulator (FD-SOI) is a compelling platform for semiconductor spin qubits, combining low power dissipation, ambipolar operation, and CMOS fabrication compatibility. However, qubit coherence remains limited by charge noise arising from interfacial dangling bonds and oxide defects, a challenge common to semiconductor qubit platforms but poorly characterized in FD-SOI at millikelvin temperatures. Here, we systematically characterize charge noise in an FD-SOI quantum dot at 12~mK using three complementary methods: power spectral density (PSD), random telegraph noise (RTN) analysis, and Allan variance, cross-validated against each other to ensure consistency. The measured spectra reveal a prominent Lorentzian contribution, indicating that noise is dominated by a small number of two-level fluctuators (TLFs) rather than the broad $1/f$ ensemble. From the measured noise we estimate a charge-qubit dephasing time of $T_2^\star \sim 0.3\,\mathrm{ns}$. The platform-independent protocol may serve as a structured benchmark for charge noise characterization across semiconductor qubit devices.

\end{abstract}

\maketitle
{\renewcommand{\thefootnote}{$\dagger$}%
 \footnotetext{These authors contributed equally to this work.}}
%------------------------------- Introduction
\section{Introduction}
\label{sec:intro}

Silicon spin qubits offer a compelling path to scalable quantum computing, combining long coherence times \cite{veldhorst2014} with industrial CMOS fabrication compatibility \cite{Maurand2016,GonzalezZalba2021}. In particular, fully depleted silicon-on-insulator (FD-SOI) platforms electrostatically confine quantum dots (QDs) in an ultrathin undoped channel~\cite{Bohuslavskyi2019}, enabling ambipolar operation~\cite{Betz2014,Bonen2019,Bohuslavskyi2024}, threshold-voltage tunability, and low power dissipation, while offering a direct path to co-integrating cryogenic CMOS control electronics~\cite{Bonen2019,Bellentani2021,GonzalezZalba2021,Xue2021}. However, as in semiconductor spin qubit platforms more broadly, coherence times and gate
fidelities in FD-SOI-based qubits remain limited by charge noise~\cite{Yoneda2018,Burkard2023,Piot2022,Spence2022,Klemt2023}, which arise from temporal fluctuations in the electrostatic
potential experienced by the qubit~\cite{Paladino2014,KirtonUren1989}, primarily due to charge
traps such as unpassivated dangling bonds at the Si/SiO$_2$
interface~\cite{Poindexter1989} and structural defects within the buried
oxide (BOX)~\cite{Theodorou2014}.

These traps are generally modeled as two-level fluctuators (TLFs), which stochastically switch between metastable states, directly modulating the electrostatic potential of the QD and introducing fluctuations in carrier transport~\cite{KirtonUren1989,Paladino2014}. A single TLF switches the QD current between two discrete levels, producing random telegraph noise (RTN) with a Lorentzian power spectral density (PSD)~\cite{Machlup1954}. The superposition of many TLFs with broadly distributed switching timescales (dwell times) gives rise to the characteristic $1/f$ spectrum observed at low frequencies~\cite{McWhorter1957,DuttaHorn1981,Paladino2014}. However, noise studies of FD-SOI devices at millikelvin temperatures, where qubits are conventionally operated, remain scarce~\cite{Spence2022,Spence2023,Bersano2022, Swift2025}, leaving the dominant noise mechanisms and the applicability of the standard $1/f$ ensemble picture in this regime poorly understood.

In this paper, we characterize charge noise in an FD-SOI quantum dot at $12\,\mathrm{mK}$ using three complementary methods. We first analyze the charge-noise power spectral density (PSD) across a range of QD occupancies and back-gate voltages, using the spectral shape and amplitude to probe the nature of the active charge traps. We complement this with a time-domain RTN study, using a recently developed training-free denoising and digitization pipeline \cite{Bai2026} to extract dwell times and the number of dominant TLFs directly from the current traces. The Allan variance of the same traces then serves as an independent check on the extracted dwell times. From the measured noise, we quantify the impact on qubit coherence by estimating the charge-qubit dephasing time $T_2^\star$. Since this protocol is platform-independent and systematic, it may provide a useful benchmark for charge noise across devices and fabrication processes.
%--------------------------------- Device Structure and Transfer Characteristics
\section{Device Structure and Transfer Characteristics}
\label{sec:dev_str}

    \begin{figure*}[!t]
        \centering
        \includegraphics[width=\textwidth]{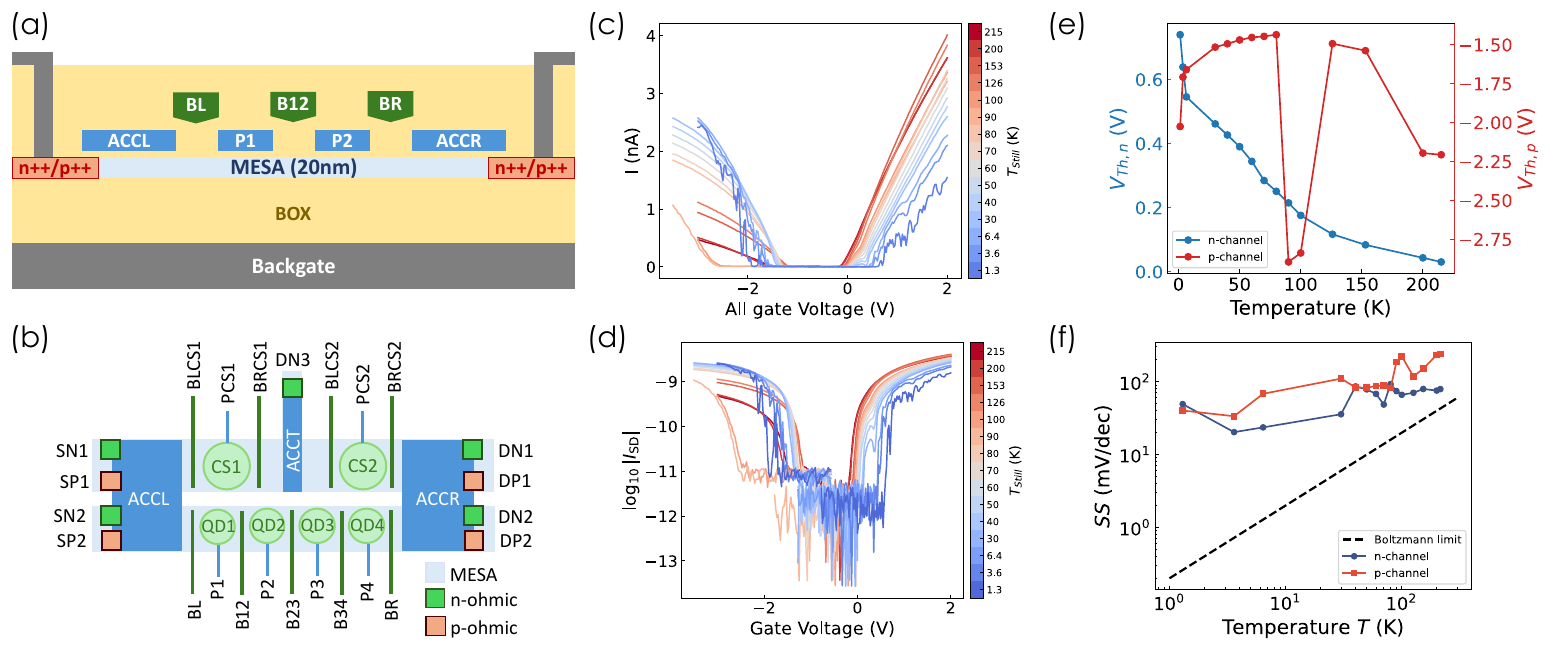} 
      \caption{(a) Cross-sectional and (b) top-view schematics of the FD-SOI device, showing the MESA channel, the two charge sensors, the four QDs in series, the fine gates, and the back gate below the BOX. (c) Turn-on curves of the bottom channel for electrons and holes at different temperatures, with $V_{\mathrm{SD}} = 250\,\mu\mathrm{V}$. (d) $\log_{10}(I_{\mathrm{SD}})$ versus gate voltage. (e) $V_{\mathrm{Th}}$ at different temperatures for electrons and holes. (f) Temperature dependence of subthreshold swing for electrons and holes. The dotted line represents the Boltzmann limit.}
        \label{fig:dev_str}
    \end{figure*}

The device used in this work is an FD-SOI quantum dot device fabricated by Semiqon Technologies Oy. The device consists of two parallel Si channels, each 20~nm thick and fully depleted, each referred to as a MESA
(Fig.~\ref{fig:dev_str}(a-b)). The top channel hosts two charge sensors (CSs) with independent reservoirs, while the bottom channel hosts four QDs in series, with a QD pitch of $\sim 100$~nm. Accumulation, barrier, and plunger gates patterned on top of the MESA are designed to define and tune the QDs, with a back gate positioned beneath the buried oxide (BOX) providing global control over carrier density. The device is ambipolar, enabling the formation of both electron and hole QDs. All noise measurements were performed at 12~mK inside a dilution refrigerator. 

The turn-on of the bottom channel was characterized at several temperatures (Fig.~\ref{fig:dev_str}(c)) for both electrons and holes, with the accumulation, barrier, and plunger gates of the bottom channel simultaneously swept with a source-drain bias ($V_{SD}$) of $250~\mu\text{V}$. The threshold voltage ($V_{\text{Th}}$) was extracted using the constant-current method~\cite{OrtizConde2002}. As temperature decreases, $V_{\text{Th}}$ monotonically increases in magnitude (Fig.~\ref{fig:dev_str}(e))~\cite{Beckers2020JEDS,Beckers2019SSE} for electrons. For holes, however, $V_{\text{Th}}$ deviates strongly from its behavior near 100~K showing abrupt jumps. These abrupt jumps may be attributed to rearrangement of charges in the oxide layer or at the semiconductor-oxide interface near a percolating channel~\cite{Catapano2026,Catapano2023TED}. Below 10~K, the turn-on curves are no longer smooth and exhibit Coulomb-oscillation-like spikes, consistent with current being carried by only a few percolating paths~\cite{Catapano2023TED,Catapano2026,Yang2020}. 
The subthreshold swing (SS) was calculated at each temperature from the $\log_{10}(I_{\text{SD}})$ vs.\ $V_{\text{G}}$ curves (Fig.~\ref{fig:dev_str}(d)) to characterize the turn-on quality. Because the low $V_{\text{SD}}$ limits the usable subthreshold range, no single fitting window could be applied consistently across all temperatures. The window was therefore chosen individually for each temperature, and at the lowest temperatures only the region before the onset of spikes was used. For both $n$- and $p$-channels, SS depends only weakly on temperature (Fig.~\ref{fig:dev_str}(f)), decreasing by only a factor of 3 to 5 while the temperature drops by a factor of 200. As a result, SS lies well above the Boltzmann limit (dotted line in Fig.~\ref{fig:dev_str}(f)). This low-temperature saturation indicates that subthreshold transport is limited by a disordered electrostatic landscape and localized band-tail states~\cite{Bohuslavskyi2019,Beckers2023TNANO}, which arise from interface traps and oxide charges near the $\mathrm{Si/SiO_2}$ interface~\cite{Catapano2023TED,Beckers2018TED}, rather than by thermal broadening ($k_{\text{B}}T$) alone. The abrupt $V_{\text{Th}}$ shifts, the irregular turn-on features below 10~K, and the saturated SS together point to a trap-rich charge environment around the QD, consistent with a collection of active two-level fluctuators (TLFs). To systematically probe this charge environment, we perform a detailed noise analysis using three statistical methods in the following sections, focusing on electron QDs.

%--------------------------------- Charge Noise
\section{Charge Noise}
\label{sec:ch_noise}

    \begin{figure}[tb]
        \centering
        \includegraphics[width=\columnwidth]{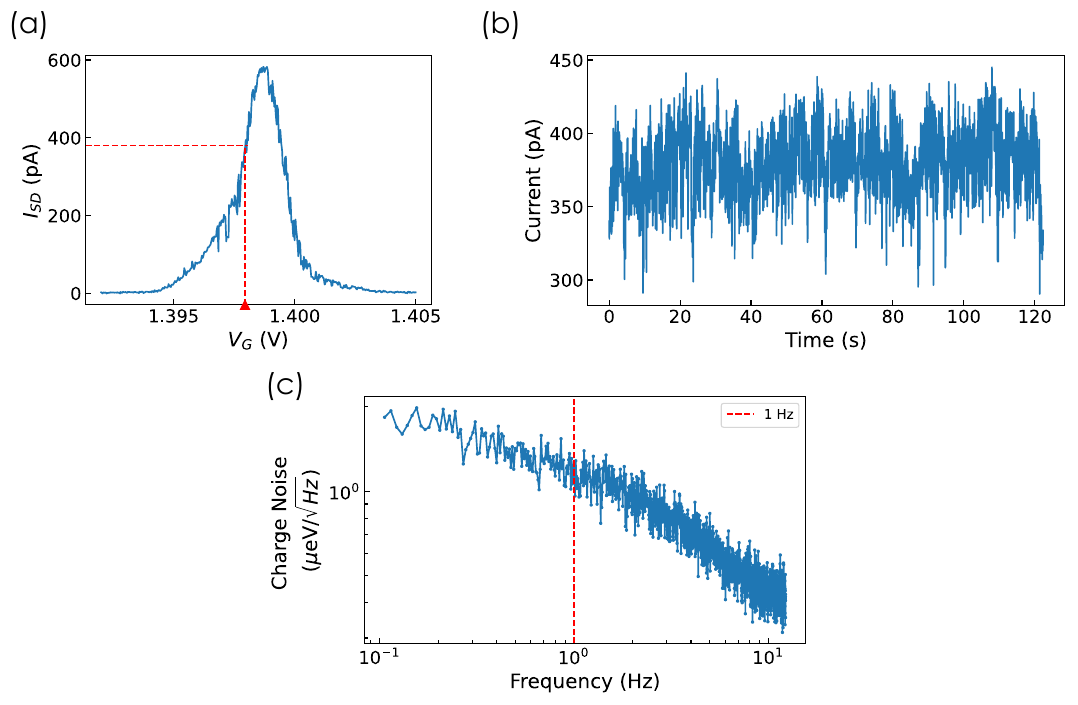} 
        \caption{(a) Coulomb peak of the studied QD. The intersection of the red dashed lines is the operating point. (b) Time trace of the source-drain current taken at the operating point. (c) Charge-noise spectrum calculated from the time trace. The red dashed line marks 1\,Hz, where $S_0$ is read off.}
        \label{fig:ch_noise}
    \end{figure}
We first characterize the charge-noise PSD in the Coulomb oscillation regime of the QD, focusing on its amplitude at 1~Hz, $S_0$, a standard metric for benchmarking charge-trap-induced noise across semiconductor qubit platforms \cite{Connors2019,PaqueletWuetz2023,Elsayed2024}. The plunger gate is biased to the flank of a Coulomb peak (Fig.~\ref{fig:ch_noise}(a)), where the transconductance is maximum and the current is most sensitive to potential fluctuations, and 2-minute current time traces are recorded (Fig.~\ref{fig:ch_noise}(b)). In this regime, current fluctuations reflect electrochemical potential fluctuations of the QD driven by TLFs in its electrostatic environment. These traces are divided into multiple windows, and the squared magnitude of their discrete Fourier transforms is averaged to obtain the current noise PSD $S_I(f)$ (Fig.~\ref{fig:ch_noise}(c))~\cite{Connors2019}:
    \begin{equation}
      S_I(f) = \frac{2}{T} \left| \mathcal{F}\{ I_{SD}(t) - \langle I_{SD} \rangle \} \right|^2
    \label{eq:SI}
    \end{equation}

    \begin{figure*}[!t]
        \centering
        \includegraphics[width=\textwidth]{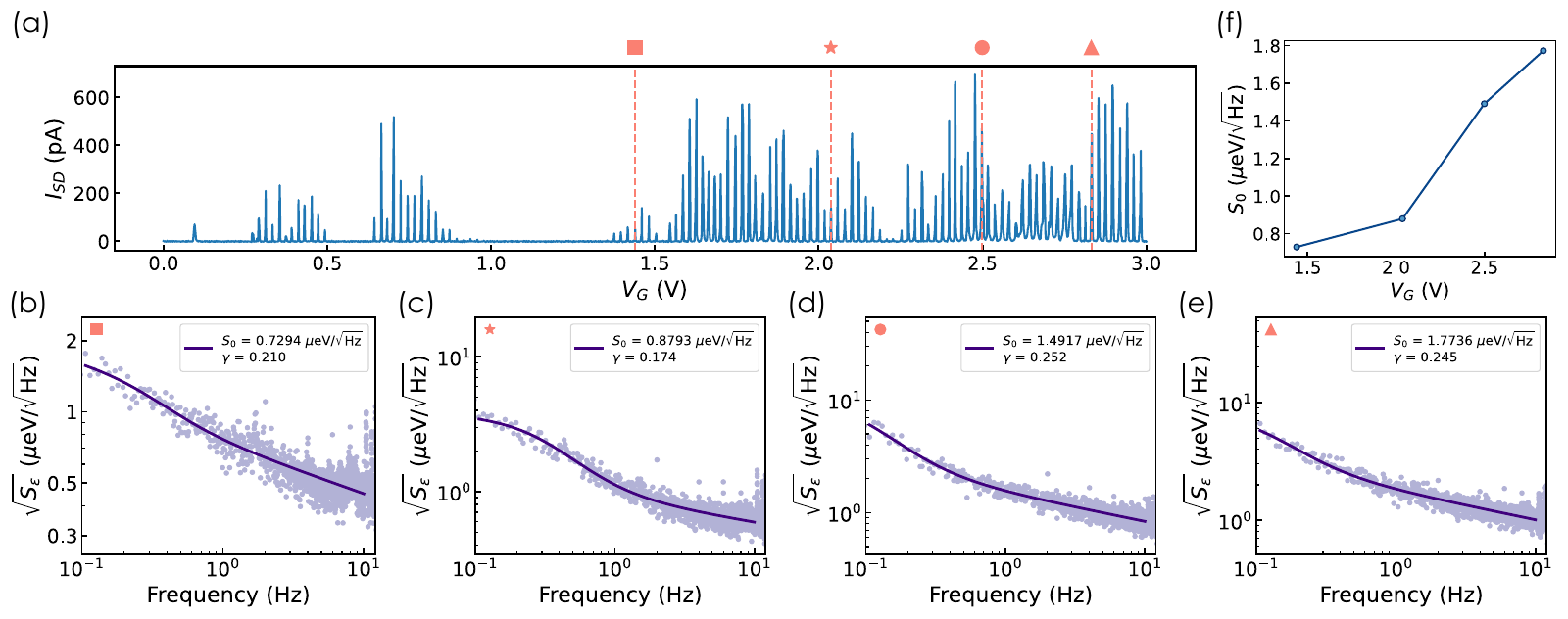} 
        \caption{(a) Coulomb oscillations across a large range of plunger gate voltage with the four studied operating points marked. (b)-(e) Charge-noise spectra at each of the four operating points, corresponding to different occupancies, fitted by the mixed Lorentzian--power-law model (Eq.~\ref{eq:fit}). The fitted $S_0$ and $\gamma$ are shown for each. (f) Plunger gate voltage dependency of $S_0$.}
        \label{fig:chn_plunger}
    \end{figure*}

    \begin{figure}[!t]
        \centering
        \includegraphics[width=\columnwidth]{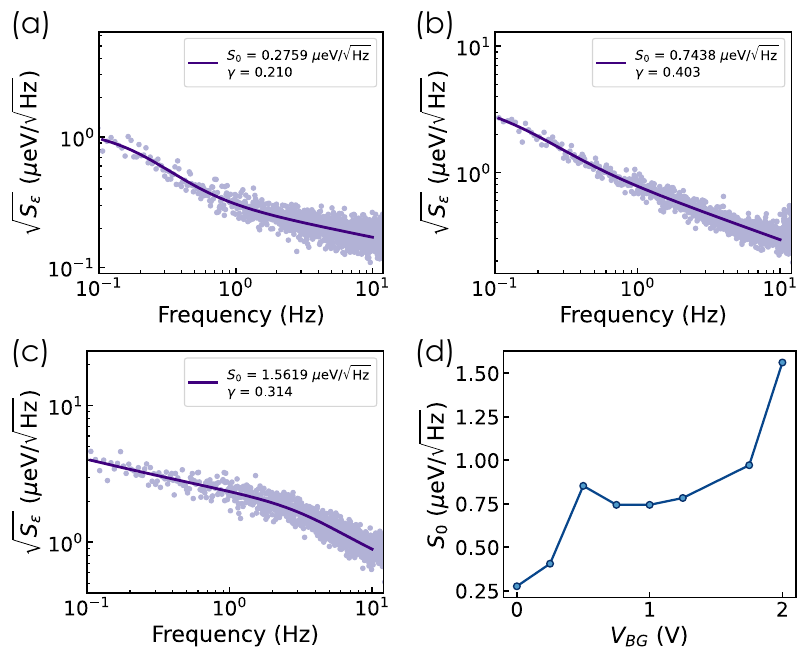} 
        \caption{(a)-(c) Charge-noise spectra at $V_{\mathrm{BG}} = 0$, 1 and 2\,V respectively, fitted to mixed Lorentzian--power-law. The fitted $S_0$ and $\gamma$ are shown for each. (d) Back gate voltage dependency of $S_0$ for eight back gate voltages between 0 and 2\,V.}
        \label{fig:chn_bg}
    \end{figure}
The slope of the Coulomb peak at the operating point and the lever arm extracted from the Coulomb diamond ($\alpha$) are used to convert $S_I(f)$ to the charge-noise PSD $S_\epsilon(f)$ following \cite{Connors2019,PaqueletWuetz2023}:
    \begin{equation}
      S_{\epsilon}(f) = \frac{\alpha^2 S_I(f)}{(\partial I / \partial V_G)^2}
    \label{eq:Seps}
    \end{equation}
The PSD was measured at different QD occupancies (Fig.~\ref{fig:chn_plunger}(a)) across four plunger gate voltages between 1.45~V and 2.82~V (Fig.~\ref{fig:chn_plunger}(b)--(e)), and at eight back gate voltages between 0 and 2~V (Fig.~\ref{fig:chn_bg}(a)--(c)) to probe the influence of $V_{\text{BG}}$ on the charge-noise PSD. The charge-noise amplitude ($S_0=\sqrt{S_\epsilon(f=1 ~\text{Hz})}$) ranges from 0.28--1.77~$\mu\text{eV}/\sqrt{\text{Hz}}$, increasing with plunger gate voltage (Fig.~\ref{fig:chn_plunger}(f)), possibly reflecting enhanced trap activity driven by the stronger local electric field. We further investigate the dependence of $S_0$ on $V_{\text{BG}}$, observing an increasing trend (Fig.~\ref{fig:chn_bg}(d)) consistent with the shift of the carrier wavefunction toward the MESA--BOX interface, resulting in greater proximity to interface and oxide traps and thus larger charge noise. Additionally, we benchmark $S_0$ against previously reported values across silicon QD platforms in Table~\ref{tab:1}.

\begin{table}[htbp]
\caption{\label{tab:1}Comparison of charge-noise amplitude at 1~Hz ($S_0$) across silicon quantum dot platforms.}
\begin{ruledtabular}
\begin{tabular}{lc}
Platform & $S_0$ ($\mu$eV/$\sqrt{\mathrm{Hz}}$) \\
\hline
Si/SiGe (5\,nm QW)~\cite{PaqueletWuetz2023} & 0.29 \\
Si/SiGe~\cite{Connors2019} & 0.59--1.87 \\
Si MOS (300\,mm)~\cite{Elsayed2024} & 0.61 \\
Si MOS (poly-Si gate)~\cite{Rahman2026} & 1.10--4.14 \\
FD-SOI (22\,nm, holes)~\cite{Swift2025} & 6.5 \\
FD-SOI (this work) & 0.28--1.77 \\
\end{tabular}
\end{ruledtabular}
\end{table}

The charge-noise PSD is then fit with a mixed Lorentzian--power-law model~\cite{Connors2019}:
    \begin{equation}
      S_\epsilon(f) = \frac{A}{f^\gamma} + \frac{B}{1 + \left(\frac{f}{f_c}\right)^2}
    \label{eq:fit}
    \end{equation}
where the corner frequency $f_c$, the power-law exponent $\gamma$, and amplitudes $A$ and $B$ are treated as free parameters. A power-law-dominated spectrum ($1/f^{\gamma}$) signifies TLFs with a broad distribution of switching rates, whereas a prominent Lorentzian term indicates that one or a few TLFs dominate~\cite{Connors2019,Ye2024,Paladino2014}. In our measurements, a power law alone was insufficient to fit the spectra, requiring the addition of a Lorentzian term, pointing to a small number of dominant TLFs near the QD. The power-law exponent $\gamma$ characterizes the frequency distribution of TLF switching rates: $\gamma = 1$ corresponds to a log-uniform distribution of dwell times, while $\gamma$ deviating strongly from 1 indicates a narrow distribution dominated by a few TLFs. The fitted $\gamma$ ranges from 0.17 to 0.40, indicating a narrow distribution of dwell times. This is probed further through time-domain analysis of longer current traces, which exhibit discrete switching events due to carrier capture and emission by the charge traps, analyzed in detail in the following section to directly extract the dwell times.
%--------------------------------- Random Telegraph Noise
\section{Random Telegraph Noise}
\label{sec:RTN}
    \begin{figure*}[!t]
        \centering
        \includegraphics[width=\textwidth]{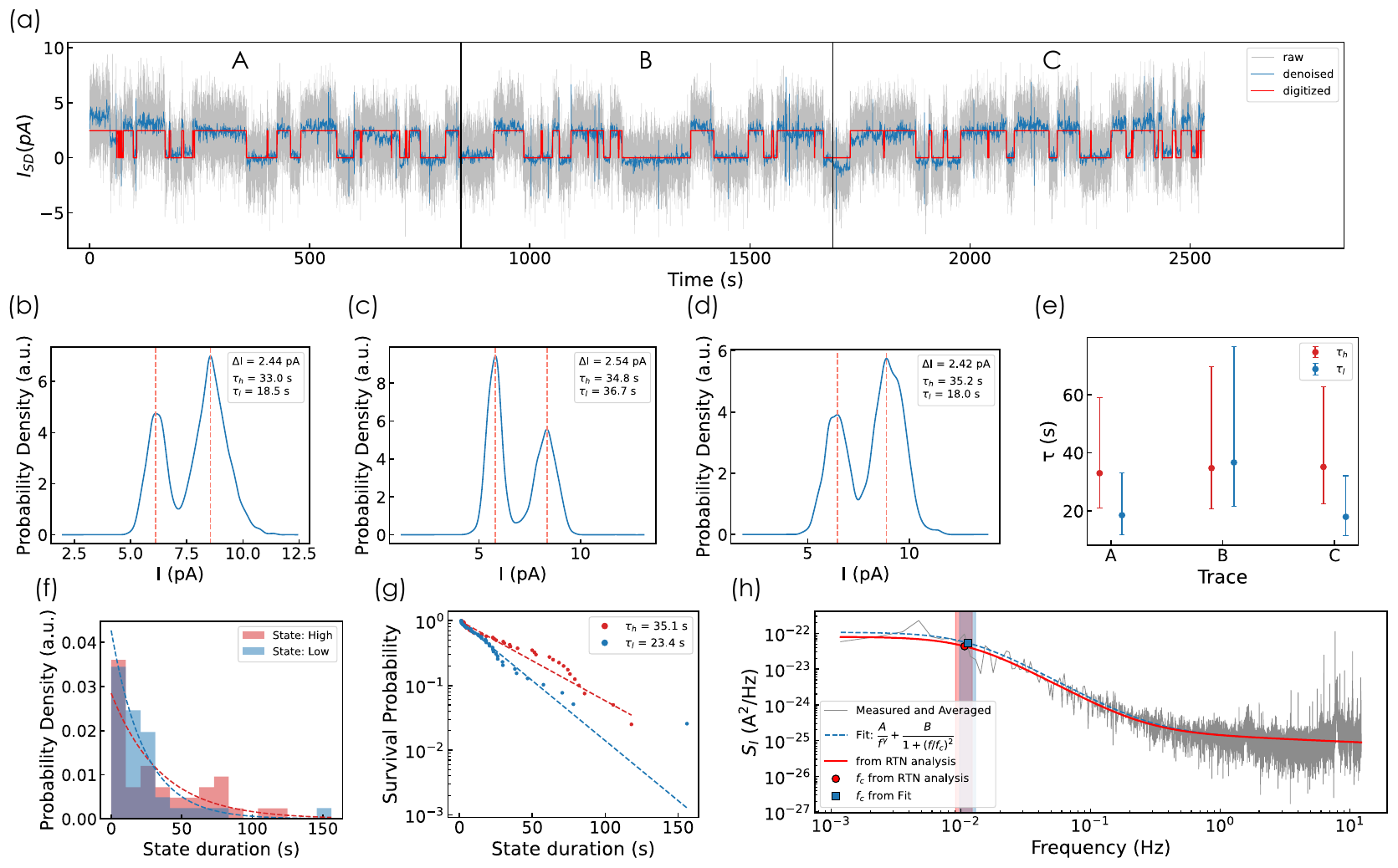} 
        \caption{(a) Three current time traces (A, B, and C) pooled together at the black vertical lines, with matched low-levels at 0\,pA. Raw, denoised and digitized traces shown in grey, blue and red respectively.(b)--(d) Density histograms of the denoised trace for respective traces A, B and C, each showing two discrete levels. (e) Extracted parameters ($\tau_h$, $\tau_l$) for each trace, with $95\%$ confidence intervals. (f) Dwell-time histograms for the high and low levels with exponential fits. (g) Survival probability of the high and low-level dwells, i.e., the fraction of dwells longer than a given state duration, on log-linear axes. Dashed lines represent single exponential fits. (h) Measured current-noise spectrum (grey) with a mixed Lorentzian--power-law fit (dashed blue). The solid red line is the RTN Lorentzian (Eq.~\ref{eq:lorentz}) plus the fitted power-law background. Markers show the corner frequency from the RTN dwell times (circle) and from the fit (square), with shaded bands giving their uncertainties.}
        \label{fig:rtn}
    \end{figure*}
To analyze the dwell times and number of TLFs, we measure random telegraph noise (RTN) by setting the plunger gate voltage of the QD to an optimal operating point as discussed in Section~\ref{sec:ch_noise}, and take longer time traces. These traces are regarded as RTN signals which show visible low and high switching events corresponding to capture and release of carriers by the TLFs. To accommodate the possibility of slower TLFs we take longer 14-minute time traces as compared to the 2-minute ones we took to measure charge-noise spectral density. We then utilize a recently introduced high-performance training-free pipeline \cite{Bai2026} to denoise and digitize these RTN signals, extract the number of TLFs from them along with the capture/release times for each TLF, with minimal manual parameter tuning.

Figure~\ref{fig:rtn}(a) shows three consecutively measured traces (A, B and C, separated by black vertical lines), with the raw, denoised and digitized signals in grey, blue and red, respectively. The pipeline denoises each trace using a dual-tree complex wavelet transform (DTCWT)~\cite{Bai2026}. The density histograms of the denoised traces [Fig.~\ref{fig:rtn}(b)--(d)] show only two discrete levels in each of the three traces, indicating a single dominant TLF whose two charge states (occupied and empty) set the high and low current levels.

The pipeline then digitizes the denoised trace by using Bayesian inference, and extracts the current difference between levels ($\Delta I$) and the dwell times $\tau_h$ and $\tau_l$. Each trace gives consistent values within $95\%$ confidence intervals as seen in Fig.~\ref{fig:rtn}(e). Thereby we pool them, discarding dwells interrupted by trace boundaries. The dwell times $\tau_h$ and $\tau_l$ are taken as the mean durations of the pooled high and low-level dwells, which are the maximum-likelihood estimates for exponentially distributed dwells. The dwell-time distributions follow single exponentials as seen in Fig.~\ref{fig:rtn}(f)-(g), consistent with a single TLF. We obtain $\tau_h = 35.1\,\mathrm{s}$ and $\tau_l = 23.4\,\mathrm{s}$, with $\Delta I = 2.47\,\mathrm{pA}$. Correcting for the pipeline's estimation bias using synthetic traces with the same noise raises these by $\approx 6\%$, finally giving $\tau_h = 37.7\,\mathrm{s}$ and $\tau_l = 24.6\,\mathrm{s}$.

The presence of a single dominant TLF agrees with our previous analysis in Section~\ref{sec:ch_noise} which indicated a few prevalent TLFs. The TLF dwell times drawn from the RTN analysis can be used to reconstruct the current-noise spectrum, as seen in Fig.~\ref{fig:rtn}(h), described as a Lorentzian ~\cite{Machlup1954,KirtonUren1989}:
\begin{gather}
  S_I(f) = \frac{4(\Delta I)^2}{\tau_{\mathrm{h}} + \tau_{\mathrm{l}}} \frac{\tau^2}{1 + (2\pi f \tau)^2} \label{eq:lorentz} \\[6pt]
  \frac{1}{\tau} = \frac{1}{\tau_{\mathrm{h}}} + \frac{1}{\tau_{\mathrm{l}}}, \quad
  f_{\mathrm{c}} = (2\pi\tau)^{-1} = \left(\tau_{\mathrm{h}}^{-1} + \tau_{\mathrm{l}}^{-1}\right)/2\pi \label{eq:fc}
\end{gather}
This current-noise spectrum drawn from time-domain RTN analysis can be compared against the direct frequency-domain current-noise PSD of the pooled trace in order to ensure the consistency of our time and frequency domain noise analysis. 

The corner frequency $f_c$ is where the Lorentzian spectrum of a TLF crosses over from a flat plateau at low frequencies to a $1/f^2$ fall-off at high frequencies. It is set by the TLF switching rate and follows directly from the dwell times (Eq.~\ref{eq:fc}). The same $f_c$ can also be read off the Lorentzian component of the fitted PSD. Fig.~\ref{fig:rtn}(h) compares the full spectra and the corner frequencies and finds them to match closely within error bounds, with $f_c = 10.7 \pm 1.6\,\mathrm{mHz}$ from RTN and $11.5 \pm 1.7\,\mathrm{mHz}$ from the PSD fit. This confirms that the time- and frequency-domain analyses describe the same TLF.

The large dwell times that we observed which are of the order of 30 seconds, hint at traps located inside the oxide. Transport to and from these traps is possibly facilitated by tunneling, which can be probed further by a fine temperature-varied analysis of dwell times.

For some measured RTN traces we observe considerable drift. However, the pipeline is unable to reliably extract parameters from these as it over-fits the drift into separate discrete levels resolving more TLFs than those actually present. Refining this could serve as a potential improvement for RTN analysis pipelines, which find wider use and applications in various other fields.
%--------------------------------- Allan Variance
\section{Allan Variance}
\label{sec:allan}
    \begin{figure}[!t]
        \centering
        \includegraphics[width=\columnwidth]{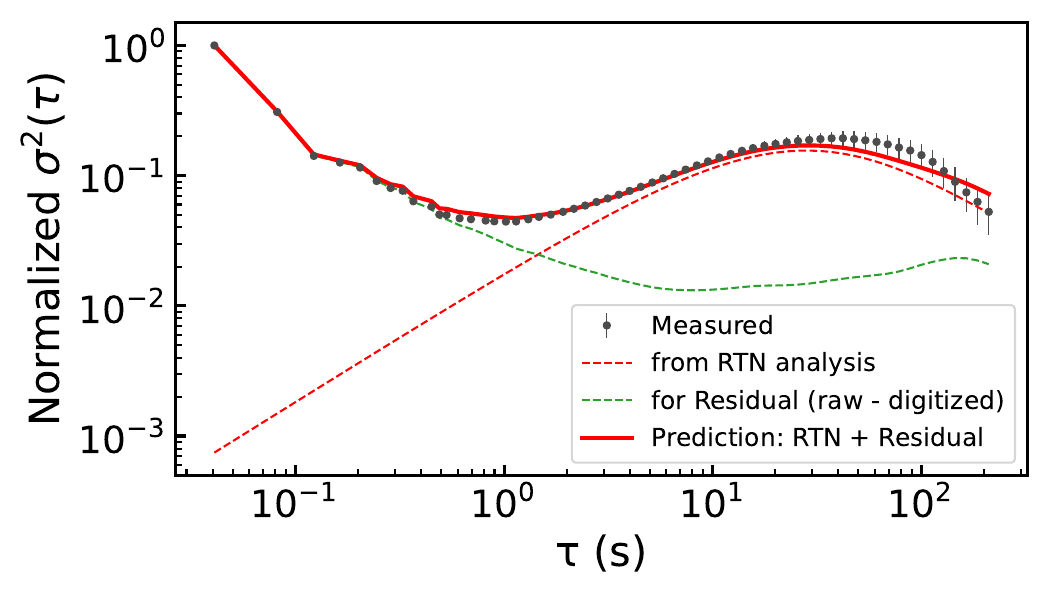} 
        \caption{Allan variance of the current versus averaging time $\tau$, normalized to its maximum. Measured values (black dot markers) are compared with the prediction (solid red) obtained by adding the RTN contribution computed from the extracted dwell times (dashed red) to that of the residual noise, i.e., raw minus digitized trace (dashed green).}
        \label{fig:allan}
    \end{figure}
As an independent validation of the dwell times extracted from the RTN pipeline, we compute the Allan variance $\sigma_I^2(\tau)$ of the pooled current trace used in Section~\ref{sec:RTN}. The Allan variance is half the mean squared difference between the current averaged over adjacent windows of length $\tau$ as described in Eqs.~\ref{eq:allan} and~\ref{eq:allanavg}~\cite{Allan1966}:
\begin{equation}
    \sigma_I^2(\tau) = \frac{1}{2}\left\langle \left( \bar{I}_{k+1}(\tau) - \bar{I}_k(\tau) \right)^2 \right\rangle
    \label{eq:allan}
\end{equation}
\begin{equation}
\bar{I}_k(\tau) = \frac{1}{\tau}\int_{k\tau}^{(k+1)\tau} I(t)\,\mathrm{d}t
    \label{eq:allanavg}
\end{equation}
It measures how much the window-averaged current changes from one window to the next. For a single TLF, $\sigma_I^2(\tau)$ shows a peak at $\tau \approx 1.89\,\tau_c$, with $1/\tau_c = 1/\tau_\mathrm{h} + 1/\tau_\mathrm{l}$ \cite{Ye2024,VanVlietHandel1982,Principato2007}. 

The measured Allan variance shows such a peak (Fig.~\ref{fig:allan}), and fitting it gives $\tau_c \approx 15$--$17\,\mathrm{s}$, consistent with $\tau_c = 14.9\,\mathrm{s}$ from the RTN dwell times. The Allan variance predicted from the extracted dwell times alone, plus the residual noise, qualitatively reproduces the measured Allan variance curve over the full range of $\tau$.
%--------------------------------- Dephasing Time
\section{Dephasing Time}
\label{sec:dephase_time}
To characterize the effects of charge noise in the context of forming spin/charge qubits from the gate-defined quantum dots in FD-SOI, the dephasing time $T_2^\star$ of the spin/charge qubit can be estimated from the measured charge noise $S_0$ and the fitted $\gamma$ as given by \cite{PaqueletWuetz2023,Shnirman2002,Bermeister2014}:
\begin{equation}
  T_2^\star = \frac{h}{\sqrt{2}\pi\sigma}, \qquad \sigma^2 = \left| \frac{\partial E}{\partial \mu} \right|^2 \times 2 \int_{f_{\mathrm{low}}}^{f_{\mathrm{high}}} \frac{S_0^2}{f^\gamma} \, df
    \label{eq:T2}
\end{equation}
Here, $\gamma$ is the power-law exponent of the mixed Lorentzian and power-law fit of the charge noise, and the prefactor $\partial E/\partial \mu$ describes the shift in qubit energy with the QD electrochemical potential and is derived by theoretically modelling the qubit system on the specific device platform. For a charge qubit, $\partial E/\partial \mu$ is equal to 1 regardless of platform. For a spin qubit, relevant theoretical modeling has not been done on FD-SOI to obtain $\partial E/\partial \mu$ yet, and we hence constrain our discussion to charge qubits in this section. The integral limits are taken to be $(1.6\,\mathrm{mHz},\, 12\,\mathrm{Hz})$ and we obtain $T_2^\star \sim 0.3\,\mathrm{ns}$ for a charge qubit, which appears to be shorter than equivalently estimated charge qubit dephasing times in other optimized thin quantum well devices such as Si/SiGe \cite{PaqueletWuetz2023}.

\section{Summary of the Protocol}
\label{sec:protocol}

\begin{figure}[!t]
    \centering
    \includegraphics[width=0.75\columnwidth]{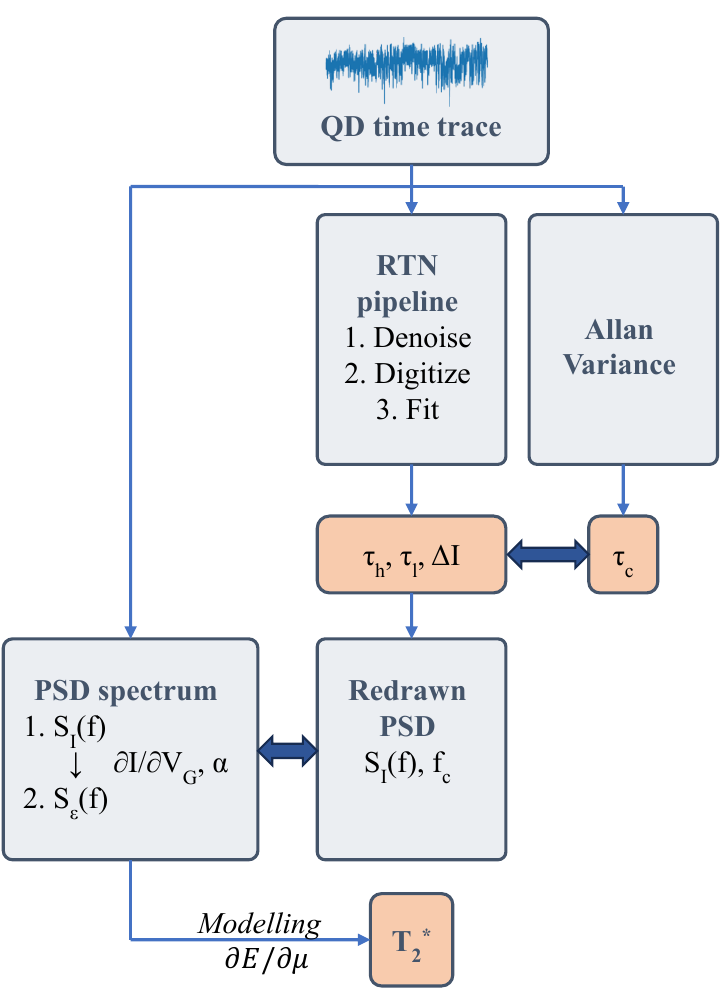}
    \caption{Summary of the three-pronged protocol. A single QD time trace is analyzed through the PSD, the RTN pipeline and the Allan variance. The dwell times from RTN are compared against the PSD fit (via $f_c$) and against the Allan variance (via $\tau_c$). $T_2^\star$ follows from $S_0$.}
    \label{fig:protocol}
\end{figure}

Fig.~\ref{fig:protocol} summarizes the three-pronged procedure, which can be applied to any gate-defined QD device:

\begin{enumerate}
    \item \textbf{Measure:} Set the plunger gate to the flank of a Coulomb peak, where the current is most sensitive to the QD potential. Record long time traces for different occupancies and back gate voltages.
    \item \textbf{PSD:} Compute $S_I(f)$ and convert it to $S_\epsilon(f)$ using the lever arm $\alpha$ and the slope $\partial I/\partial V_G$. Read off PSD at 1\,Hz ($S_0$) for benchmarking, and fit the mixed Lorentzian--power-law model to obtain $\gamma$ and $f_c$.
    \item \textbf{RTN:} Denoise and digitize the traces to obtain $\tau_h$, $\tau_l$, $\Delta I$ and the number of TLFs. Reconstruct the Lorentzian $S_I(f)$ from these and compare its $f_c$ with the PSD fit.
    \item \textbf{Allan variance:} Compute $\sigma_I^2(\tau)$ of the same traces and compare the position of its peak with the $\tau_c$ expected from the RTN dwell times.
    \item \textbf{Dephasing Time:} Estimate $T_2^\star$ from $S_0$ and the fitted $\gamma$ found in PSD analysis, as per Eq.~\ref{eq:T2}.
\end{enumerate}

Agreement between steps 2-4 indicates that the extracted TLF parameters are not artifacts of any single method, while disagreement flags problems such as drift in the trace. The only platform-specific input is $\partial E/\partial\mu$ in step 5, which must come from modelling of the qubit system. The outputs ($S_0$, $\gamma$, number of TLFs, dwell times and $T_2^\star$) can be compared directly across devices and fabrication runs.

%--------------------------------- Conclusion
\section{Conclusion}
\label{sec:conc}
In summary, we have characterized charge noise in an FD-SOI quantum dot at $12\,\mathrm{mK}$ with three complementary methods. The charge-noise PSD, measured at several QD occupancies and back gate voltages, gives $S_0 = 0.28$-$1.77\,\mu\mathrm{eV}/\sqrt{\mathrm{Hz}}$, comparable to values reported for Si MOS and Si/SiGe quantum dots. $S_0$ increases with both plunger-gate and back-gate voltage. The latter indicates that as the carrier wavefunction shifts towards the MESA--BOX interface, the QD becomes more strongly exposed to charge noise from interface and oxide traps. The spectra could not be fit by a power law alone and required a Lorentzian term, and the fitted exponent $\gamma = 0.17$-$0.4$ deviates strongly from 1. Both point to a few dominant TLFs with a narrow range of dwell times and not a broad $1/f$ ensemble.

RTN analysis of 14-minute traces with a training-free denoising and digitization pipeline resolves a single dominant TLF with $\tau_h = 37.7\,\mathrm{s}$, $\tau_l = 24.6\,\mathrm{s}$ and $\Delta I = 2.47\,\mathrm{pA}$. The Lorentzian reconstructed from these dwell times matches the measured PSD, with corner frequencies of $10.7 \pm 1.6\,\mathrm{mHz}$ (RTN) and $11.5 \pm 1.7\,\mathrm{mHz}$ (PSD fit). The Allan variance of the same traces gives $\tau_c \approx 15$-$17\,\mathrm{s}$, against $14.9\,\mathrm{s}$ from the dwell times. The three methods are therefore consistent with each other and describe the same TLF, and dwell times of tens of seconds suggest deep oxide traps. From the measured noise we estimate a charge-qubit dephasing time $T_2^\star \sim 0.3\,\mathrm{ns}$, which appears shorter than in Si/SiGe, so charge noise remains a significant coherence limit in FD-SOI. Further work can be done with temperature-dependent dwell-time measurements to investigate the trap dynamics and FD-SOI-specific modelling of $\partial E/\partial\mu$ to extend the $T_2^\star$ estimate to spin qubits. Additionally, RTN pipelines capable of handling drift can be further developed. We expect this suggested systematic platform-independent protocol to provide foundries a structured way to diagnose charge noise in solid-state qubit devices.

\section*{Data availability statement}
The data that support the findings of this study are available
from the corresponding authors upon reasonable request.
%--------------------------------- Acknowledgements
\begin{acknowledgments}
We thank Amruta Sadhu for fruitful discussions and comments. We thank the Defence Research and Development Organisation (DRDO), and the National Quantum Mission (NQM) under the Department of Science and Technology (DST), Government of India (GoI) for funding support.
\end{acknowledgments}

\bibliography{ref}

\end{document}